\documentclass[conference]{IEEEtran}
\IEEEoverridecommandlockouts
\makeatletter
\def\@IEEENORMtitlevspace{0.3\baselineskip}
\def\@IEEEMINtitlevspace{0.2\baselineskip}
\def\@IEEEauthorblockconfadjspace{-8.5pt}% title-to-author gap
\makeatother

\usepackage{booktabs}
\usepackage{multirow}
\usepackage{tabularx}
\usepackage{siunitx}
\usepackage{array}

\usepackage{cite}
\usepackage{amsmath,amssymb,amsfonts}
\usepackage{algorithmicx}
\usepackage{algcompatible}
\usepackage{graphicx}
\usepackage{textcomp}
\usepackage{xcolor}
\usepackage{comment}
\usepackage{makecell}
\usepackage{enumitem}
\def\BibTeX{{\rm B\kern-.05em{\sc i\kern-.025em b}\kern-.08em
    T\kern-.1667em\lower.7ex\hbox{E}\kern-.125emX}}

\usepackage{url}
\usepackage{xspace}
\usepackage{booktabs}
\usepackage{algorithm}
\usepackage{algpseudocode}
\usepackage{enumerate}
\usepackage{multirow}

\newcommand{\hz}[1]{\textcolor{red}{\textbf{#1}}}
\newcommand{\pname}{{DTPO}\xspace}

\makeatletter
\g@addto@macro\normalsize{%
  \setlength\abovedisplayskip{4pt plus 2pt minus 1pt}%
  \setlength\belowdisplayskip{4pt plus 2pt minus 1pt}%
  \setlength\abovedisplayshortskip{2pt plus 2pt}%
  \setlength\belowdisplayshortskip{3pt plus 2pt minus 1pt}}
\makeatother
\usepackage{eso-pic}
\AddToShipoutPictureBG*{%
  \AtPageUpperLeft{\raisebox{-0.45in}{\makebox[\paperwidth]{\footnotesize\itshape This paper has been accepted for publication at IEEE INFOCOM 2027.}}}}

\begin{document}

\title{
Sim-to-Real Transfer of Cellular AI-RAN Control with XXXX (DIGITAL TWINS)\\
}

\title{Understanding the Sim-to-Real Gap of Digital Twins for Cellular Radio Access Networks}
\title{On the Sim-to-Real Gap of Digital Twins for Cellular Radio Access Networks}
\title{On the Sim-to-Real Gap of Digital Twins for Cellular AI-RAN}
\title{Digital Twin for 5G AI-RAN: Sim-to-Real Gap Measurement and Optimization \vspace{-0.0in}}

% \and
% \and
% \and
% \and
% \and

\author{\IEEEauthorblockN{Peihao Yan, Ruxin Lin, Qijun Wang, and Huacheng Zeng}
\IEEEauthorblockA{Department of Computer Science and Engineering, Michigan State University, USA}}
\IEEEaftertitletext{\vspace{0.05in}}

\maketitle

\begin{abstract}
Digital twins are emerging as key enablers for AI-native radio access networks (AI-RANs), supporting data generation, policy validation, and what-if analysis without disrupting operational networks. Their utility, however, depends on how faithfully they reproduce real-world cellular behavior, yet wireless digital-twin fidelity remains poorly understood. We present, to our knowledge, the first systematic measurement and optimization study of the sim-to-real gap in a cellular digital twin. We construct a digital twin of a live 5G O-RAN deployment by coupling a map-based ray-tracing channel simulator with a full-stack O-RAN platform, and quantify channel- and network-level discrepancies using real-world measurements. We then develop Digital-Twin Parameter Optimization (\pname), a Bayesian optimization framework that calibrates environmental and radio parameters. Experiments show that the calibrated twin cannot accurately reproduce instantaneous channel realizations but closely matches network-level behavior, with mean gaps of 2.3\%, 5.1\%, and 5.5\% for per-user throughput, block error rate, and channel quality indicator, respectively. Moreover, AI models and policies trained in the calibrated twin transfer to the real deployment without fine-tuning; a slicing policy achieves 89.1\% eMBB satisfaction, 95.3\% mMTC success, and 3.1\% URLLC delay-violation rate. 
These findings demonstrate that the fidelity of cellular digital twins should be evaluated based on their ability to reproduce network-level behavior rather than exact channel realizations.
Source code and demo videos are available at: 
\textcolor{blue}{\url{https://dtpo-source.github.io/DTPO/}}
\end{abstract}


\section{Introduction}
% \hz{add references throughout the introduction section}
% Motivation

Cellular radio access networks (RANs) are becoming increasingly complex due to the growing diversity of wireless services. 
Modern Open RAN (O-RAN) architectures \cite{agarwal2025open,yan2025xdiff} expose programmable interfaces that enable AI algorithms to optimize radio resource management \cite{agarwal2022comprehensive}, scheduling \cite{longhi2025tailo}, mobility management \cite{hassan2022vivisecting,yan2026tarmm}, and network slicing \cite{yan2025near}. While AI has demonstrated remarkable performance improvements for these tasks 
\cite{tang2023ai}, its deployment faces several fundamental challenges. 
For example, supervised learning methods require large volumes of labeled data, whose collection is costly, time-consuming, and often impractical in operational cellular networks; 
Online learning algorithms such as deep reinforcement learning rely on exploration to discover high-performing policies \cite{lu2026eexapp}, yet exploratory actions may temporarily degrade network performance or even violate service-level agreements, making direct learning on production networks unsafe. 
Furthermore, network operators frequently rely on what-if analysis to evaluate new algorithms, protocol configurations, and deployment strategies before rollout, requiring a controllable environment that faithfully reproduces the behavior of the real network. These challenges have made realistic network simulation an indispensable component of AI-native RAN design.

% Digital Twins and Research Gap

Digital twins have recently emerged as a promising paradigm for AI-native 5G/6G radio access networks. Early studies established the vision, architecture, and enabling technologies of digital twin networks for future wireless systems, highlighting their potential for AI training, network management, and closed-loop optimization \cite{nguyen2021digital,lin20236g,faye20246g}. More recent efforts have focused on O-RAN digital twins, including architectural frameworks, open experimentation platforms, and AI-driven optimization for autonomous RAN control \cite{yan2025near,nguyen2024digital,huang2025ai,liu20256g}. Despite these advances, the effectiveness of a digital twin fundamentally depends on its ability to faithfully reproduce the behavior of the deployed cellular network. Existing work primarily emphasizes system architecture and AI applications, while the fidelity of wireless digital twins and the sim-to-real gap between digital twins and operational cellular networks remain unexplored. Without understanding this gap, it is difficult to assess whether AI models trained or validated in a digital twin can be reliably transferred to real deployments.

% Our Approach

In this paper, we present the first systematic study of the sim-to-real gap in cellular digital twins. To enable a controlled comparison, we build a digital twin of a real 5G O-RAN deployment by integrating the open-source NVIDIA Aerial Omniverse Digital Twin (AODT) \cite{nvidia_aodt_docs} with the open-source OCUDU full-stack O-RAN software platform, including the O-RU, O-DU, O-CU, Open5GS core, and Near-RT RIC. The digital twin and the real deployment therefore execute an identical 5G protocol stack from the physical layer to the RIC, differing mainly in the wireless propagation environment: the digital twin employs map-generated ray-tracing channels, whereas the real system communicates over real over-the-air channels between commercial base stations and smartphones. This architecture enables an apples-to-apples comparison of digital and real networks while isolating the impact of wireless channel modeling on end-to-end network behavior. 

% Challenges and Technical Innovation

A major technical challenge in constructing a high-fidelity cellular digital twin is the optimization of the ray-tracing environment. Numerous environmental and hardware parameters, including electromagnetic material properties, vegetation characteristics, gNB antenna configurations, and receiver noise models, jointly determine the simulated propagation channel, yet many of these parameters are difficult to measure directly and exhibit highly coupled effects on network performance. To address this challenge, we develop a Bayesian optimization framework that automatically calibrates the digital twin by optimizing key environmental and radio parameters with respect to measurements collected from the real network. Rather than manually tuning individual parameters, our framework efficiently searches the high-dimensional parameter space to minimize the discrepancy between simulated and measured network behavior, improving the fidelity of the digital twin.

% Sim-to-Real Gap Measurement

Using the calibrated digital twin, we quantify the sim-to-real gap through extensive experiments on a live 5G O-RAN deployment under both stationary and mobile user scenarios. During experiments, smartphones continuously record their GPS trajectories while the O-RAN platform collects measurements spanning the physical, MAC, and network layers, including channel state information (CSI), RSRP, SINR, CQI, BLER, throughput, and protocol statistics. These measurements are replayed in the digital twin under identical user trajectories and network configurations, allowing the ray-tracing engine and full-stack O-RAN software to reproduce the corresponding wireless channels and end-to-end network behavior. This measurement methodology enables a comprehensive evaluation of the sim-to-real gap from wireless propagation to application-level network performance.

% Key Findings

% Our experimental study yields two important observations. First, even after extensive parameter optimization, current ray-tracing-based digital twins are unable to accurately reproduce instantaneous wireless channel realizations, revealing an inherent limitation of deterministic channel modeling. Second, despite this channel mismatch, the calibrated digital twin closely reproduces network-level behavior, achieving sim-to-real gaps of only 3.0\%, 2.0\%, and 5.5\% for per-user throughput, BLER, and CQI, respectively. These results suggest that the fidelity of cellular digital twins should not be judged by exact channel reconstruction but rather by their ability to reproduce the resulting network behavior. This observation provides a new perspective for evaluating wireless digital twins and establishes an empirical foundation for trustworthy AI-RAN development, validation, and deployment.

Our experiments reveal a key cross-layer distinction: although extensive optimization cannot eliminate the mismatch in instantaneous channel realizations, it substantially improves network-level fidelity and enables effective downstream AI-RAN transfer. This finding suggests that cellular digital-twin fidelity should be evaluated by the ability to preserve task-relevant network behavior rather than by exact channel reconstruction alone.

\begin{table}[t]
\caption{Summary of sim-to-real gap measurement at different layers.}\vspace{-0.1in}
\label{tab:cross_layer_gaps}
\setlength{\tabcolsep}{2.1pt}
\renewcommand{\arraystretch}{0.7}
\begin{center}
\scriptsize
\begin{tabular}{clcc}
\toprule
\textbf{Level} &
\textbf{Metric} &
\textbf{Signed Gap} &
\textbf{Relative Gap} \\
\midrule

\multirow{2}{*}{Channel}
& Magnitude
& $+0.0839$
& $20.1\%$ \\

& Phase
& $+1.24$ rad
& $39.5\%$ \\

\midrule

\multirow{7}{*}{Network}
& RSRP
& $+2.02$ dB
& $1.77\%$ \\

& UL throughput
& $-3.97$ Mbps
& $1.63\%$ \\

& DL throughput
& $-17.12$ Mbps
& $3.02\%$ \\

& CQI
& $+0.83$
& $5.51\%$ \\

& PUSCH SINR
& $-1.17$ dB
& $6.38\%$ \\

& UL BLER
& $+0.71$ pp
& $5.27\%$ \\

& DL BLER
& $+0.85$ pp
& $4.85\%$ \\

\midrule

\multirow{4}{*}{Application}
& Throughput prediction error
& $+17.10$ Mbps
& $8.78\%$ \\

& eMBB satisfaction
& $-3.4$ pp
& $3.68\%$ \\

& URLLC violation
& $+0.8$ pp
& $34.78\%$ \\

& mMTC success
& $-1.3$ pp
& $1.35\%$ \\

\bottomrule
\end{tabular}

\vspace{0.03in}
\scriptsize
\begin{minipage}{\columnwidth}
\scriptsize
\textit{Notation:}
$\mathrm{pp}$ denotes percentage points.
The signed gap is
$\Delta_s=\bar{x}^{\mathrm{DT}}-\bar{x}^{\mathrm{R}}$,
and the relative gap is
$\Delta_r=|\Delta_s/\bar{x}^{\mathrm{R}}|\times100\%$.
The phase gap is normalized by $\pi$.
\end{minipage}
\vspace{-0.3in}

\end{center}
\end{table}

Table~\ref{tab:cross_layer_gaps} summarizes our experimental observation on the sim-to-real gaps after \pname optimization across the physical, network, and application layers. Experimental results reveal a clear cross-layer distinction: although substantial mismatch remains in instantaneous channel realizations, the calibrated digital twin closely reproduces network-level behavior and supports effective downstream AI-RAN transfer. These findings suggest that cellular digital-twin fidelity should be evaluated by its ability to preserve task-relevant network behavior rather than by exact channel reconstruction alone.

The findings of this paper are summarized as follows.
\begin{itemize}[leftmargin=0.15in]
    \item \textbf{Physical-Layer Channel Gap:} Even after extensive optimization, ray-tracing-based digital twins cannot accurately reproduce instantaneous channel coefficients in magnitude and phase across frequencies, time, and locations.
    \item \textbf{Network-Layer KPI Gap:} Despite residual channel mismatch, the digital twin reproduces network KPIs across diverse mobility and bandwidth conditions, limiting the gaps in throughput, BLER, and CQI to 2.3\%, 5.1\%, and 5.5\%, respectively. 
    
    \item \textbf{Application Performance Gap:} The digital twin enables effective sim-to-real transfer for AI in RAN. A DNN throughput
    predictor tracks real-world throughput without fine-tuning, with prediction error less than 8.8\%.
    A DRL model for resource slicing achieves 89.1\% eMBB satisfaction, 95.3\% mMTC success, and 3.1\% URLLC delay-violation
    rate, close to real-data trained performance.
    
\end{itemize}

% The contributions of this paper are summarized as follows.

% \begin{itemize}[leftmargin=0.15in]
% \item 
% We present the first systematic measurement study of the sim-to-real gap in cellular digital twins by building an end-to-end digital twin of a real 5G O-RAN deployment and quantifying fidelity from wireless channels to network-layer KPIs.

% \item 
% We develop a Bayesian optimization framework that automatically calibrates the ray-tracing digital twin by jointly optimizing environmental and radio parameters to minimize the sim-to-real gap.

% \item 
% Through extensive experiments on a live 5G O-RAN testbed, we demonstrate that accurate reproduction of network-level behavior, rather than instantaneous channel realizations, is the appropriate criterion for evaluating the fidelity of cellular digital twins, providing new insights for AI-native 5G/6G RAN design.
% \end{itemize}
% \clearpage

\section{A Digital Twin of 5G AI-RAN}

\begin{figure}
    \centering
    \includegraphics[width=1\linewidth]{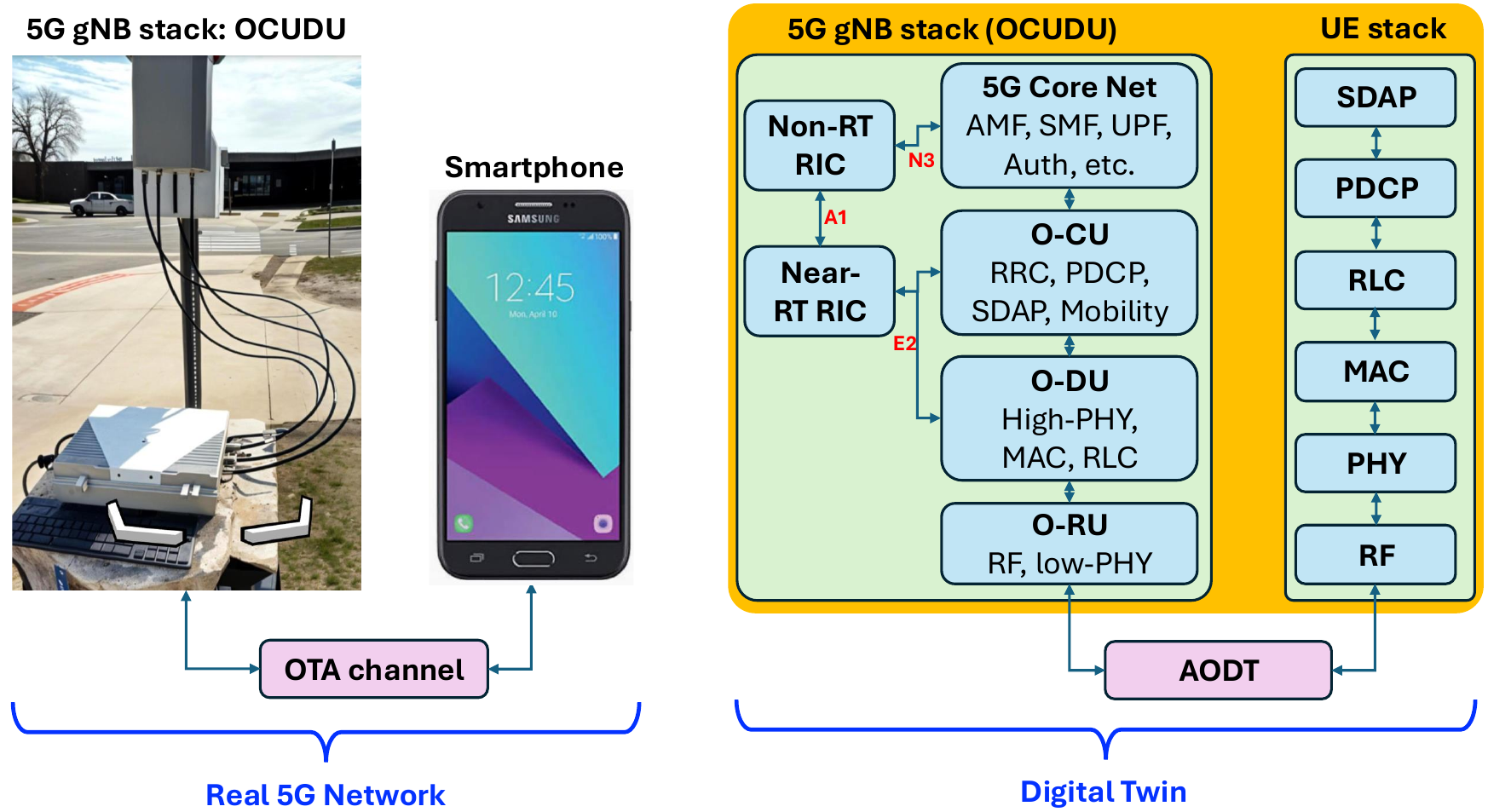}\vspace{-0.1in}
    \caption{Illustration of a real 5G O-RAN system and its digital twin.}\vspace{-0.1in}
    \label{fig:digital_twin}
\end{figure}

\subsection{Our Digital Twin of 5G AI-RAN}
\label{sec:testbed}

\textbf{A 5G O-RAN Testbed.}
As illustrated in Fig.~\ref{fig:digital_twin}, we build a 5G O-RAN testbed to collect real-world measurements and evaluate the fidelity of the digital twin. The testbed consists of one commercial O-RU, one O-DU, one O-CU, an Open5GS 5G core network, a Near-RT RIC, and a Non-RT RIC. The O-DU and O-CU execute the OCUDU O-RAN protocol stack~\cite{ocudu_manual}, while the Near-RT and Non-RT RICs are deployed on a local server equipped with an NVIDIA RTX A6000 GPU. The system operates in the n78 band under an FCC experimental license with a center frequency of 3350.01~MHz and a subcarrier spacing of 30~kHz. It supports configurable channel bandwidths from 20~MHz to 100~MHz and a 4$\times$4 MIMO configuration. The commercial O-RU transmits with a maximum output power of 20~W, providing maximum 1~km outdoor coverage and Internet connectivity to commercial smartphones. During experiments, the smartphones continuously communicate with the O-RAN infrastructure while measurements from the physical, MAC, and network layers are collected for subsequent comparison with the digital twin.

\textbf{Digital Twin.}
A digital twin is implemented using the NVIDIA Aerial Omniverse Digital Twin (AODT), which runs on a GPU server and interfaces with a full-stack O-RAN software platform, as illustrated in Fig.~\ref{fig:digital_twin}. The digital twin employs the same OCUDU gNB protocol stack as the real deployment, while the UE is implemented using the OpenAirInterface (OAI) UE stack. Consequently, the protocol stacks, from the physical layer to the core network, are identical between the real system and the digital twin, and the main difference lies in the wireless propagation environment.
% Implementation-specific UE receiver algorithms (e.g., channel estimation and equalization) may still differ, and their effects are partially absorbed by the calibrated receiver-noise and RF-offset parameters ($\boldsymbol{\theta}_{\mathrm{n}}$ and $\boldsymbol{\theta}_{\mathrm{rf}}$ in Table~\ref{tab:dt_parameters}).
In the real deployment, packets are transmitted through the over-the-air radio channel. In contrast, the digital twin replaces the physical wireless channel with a site-specific channel generated by AODT, while preserving the remaining protocol stack unchanged.

% \textbf{3D Map for Channel Generation.}
% To generate high-fidelity, site-specific wireless channels, AODT requires an accurate representation of the physical environment surrounding the base station, including buildings, roads, vegetation, terrain, and other major objects, together with the precise locations of the base station and smartphones. Such information can be obtained from publicly available 3D geospatial datasets, including CityGML-based city models \cite{groger2012citygml} that cover many urban areas worldwide. We import the 3D map corresponding to the real deployment area into AODT and align it with the measured base station location and GPS-based smartphone trajectories. Based on the resulting scene geometry and environmental properties, AODT performs deterministic ray tracing to model line-of-sight propagation, reflection, diffraction, scattering, and penetration, thereby generating channels that are geographically consistent with the real network environment. Fig.~\ref{fig:placeholder} illustrates the ray-tracing channel generation over the 3D map corresponding to our real 5G network deployment.

\begin{figure}
    \centering
    \includegraphics[width=0.99\linewidth]{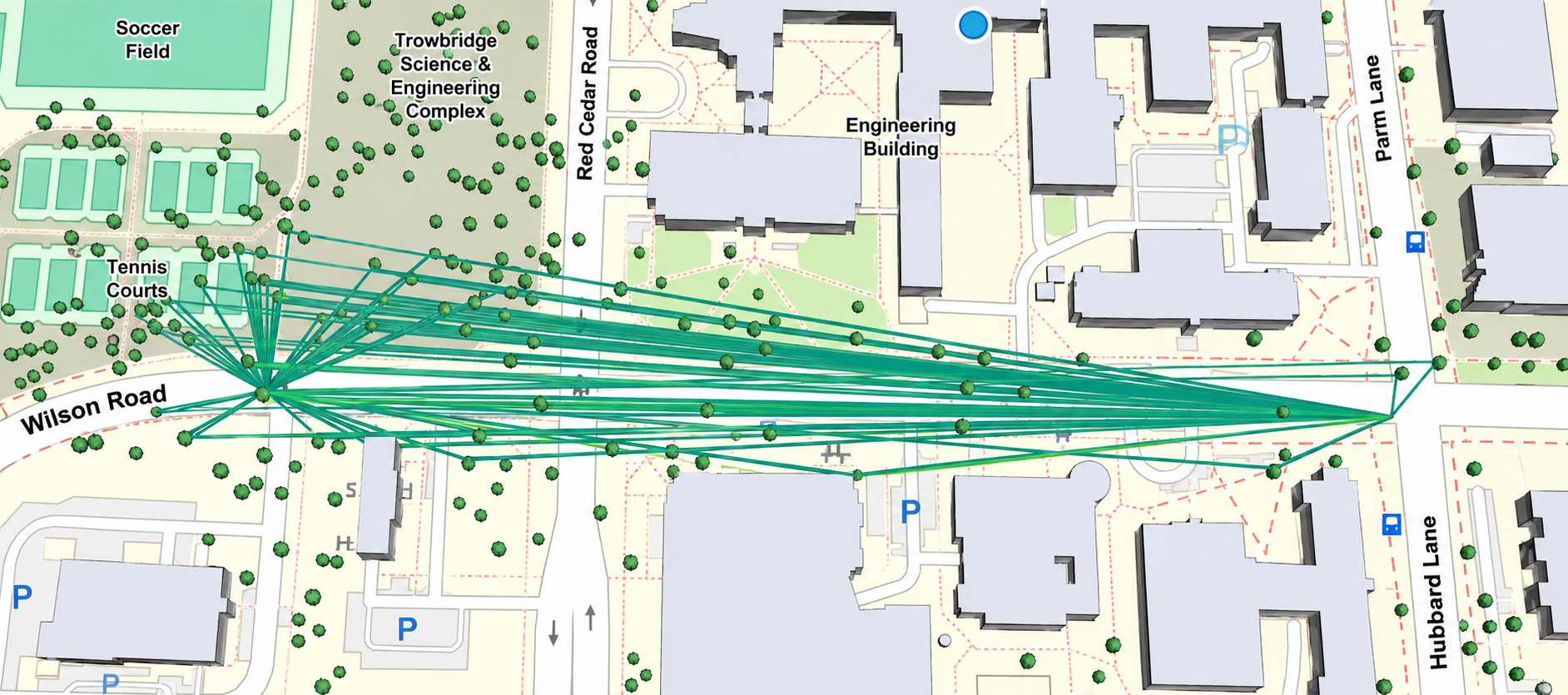}\vspace{-0.1in}
    \caption{Digital twin generates ray-tracing wireless channels using the 3D map of the real 5G system and the GPS-based trajectory of smartphones.}\vspace{-0.15in}
    \label{fig:placeholder}
\end{figure}

\textbf{3D Map for Channel Generation.}
To generate site-specific wireless channels, AODT requires a 3D representation of the surrounding environment, including buildings, roads, vegetation, and terrain, together with accurate base-station and UE locations. Such information can be obtained from public 3D geospatial datasets, such as CityGML-based city models \cite{groger2012citygml}. We import the map of the real deployment area into AODT and align it with the measured base-station location and GPS-based UE trajectories. AODT then performs deterministic ray tracing to model line-of-sight propagation, reflection, diffraction, scattering, and penetration, producing channels consistent with the deployment geometry. Fig.~\ref{fig:placeholder} illustrates this process for our real 5G deployment.

% \textbf{End-to-End Network Simulation.}
% To reproduce the wireless environment, we first conduct measurements on the real O-RAN deployment. During data collection, each smartphone records its GPS coordinates, timestamp, and mobility trajectory, while the O-RAN platform simultaneously logs channel measurements and network statistics, including CSI, RSRP, SINR, CQI, BLER, and throughput. The recorded GPS trajectory is then imported into AODT together with a three-dimensional digital map of the deployment area. Using the scene geometry, electromagnetic material properties, and gNB configuration, AODT performs deterministic ray tracing to simulate line-of-sight propagation together with reflection, diffraction, scattering, and penetration effects, thereby generating channel impulse responses (CIRs) and channel frequency responses (CFRs) corresponding to the measured UE locations. These generated channels are injected into the OCUDU protocol stack through the AODT-OCUDU interface, replacing the over-the-air channel while leaving the remaining network execution unchanged. As a result, the digital twin reproduces the complete end-to-end network behavior under the same user trajectories and network configurations, enabling a direct comparison between simulated and real cellular networks.

\textbf{End-to-End Network Simulation.}
To enable a controlled end-to-end comparison, we first collect real-world measurements from the O-RAN deployment. Each smartphone records its GPS-stamped trajectory, while the O-RAN platform logs channel and network measurements, including CSI, RSRP, SINR, CQI, BLER, and throughput
% , where RSRP refers to the uplink RSRP measured at the gNB and is reported as a relative power level in dB
. The recorded trajectory is replayed in AODT, which generates the corresponding channel impulse responses (CIRs) and channel frequency responses (CFRs) using the 3D map and gNB configuration described above. These channels are injected into the OCUDU protocol stack through the AODT–OCUDU interface, replacing only the over-the-air channel while leaving the remaining network execution unchanged. This setup enables a direct comparison between the digital twin and the real network under the same UE trajectories and network configurations.

\subsection{Sim-to-Real Gap}

\textbf{Physical-Layer Channel.}
Ideally, the wireless channels generated by AODT should closely match those observed in the real 5G network; under such conditions, the digital twin can faithfully reproduce the physical-layer behavior of the deployed system. To evaluate this channel fidelity, we collect extensive complex channel coefficients~\cite{yan2025spp} across OFDM subcarriers and over successive OFDM symbols at 788 locations, and generate the corresponding channels in AODT using the same UE locations and trajectories. 
% \fcolorbox{gray}{gray}
\emph{\textbf{Our measurements show that the AODT-generated channels differ substantially from the real channels in both the frequency and temporal domains.}}

\begin{figure}[t]
    \centering
    \includegraphics[
        trim=0 0 0 0,
        clip,
        width=\linewidth
    ]{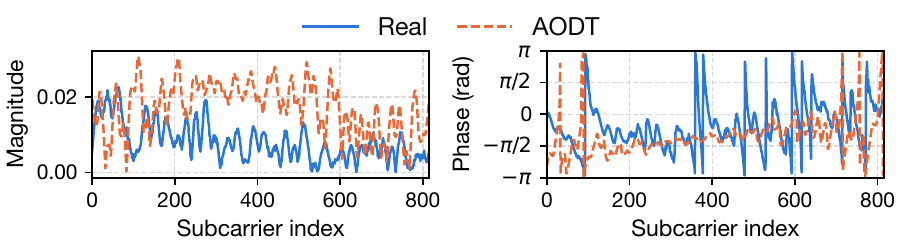}\vspace{-0.1in}
    \caption{Sim-to-real gap of channel coefficients across OFDM subcarriers.}\vspace{-0.15in}
    \label{fig:02_csi_representative_all_subcarriers}
\end{figure}

\begin{figure}[t]
    \centering
    \includegraphics[
        trim=0 0 0 0,
        clip,
        width=\linewidth
    ]{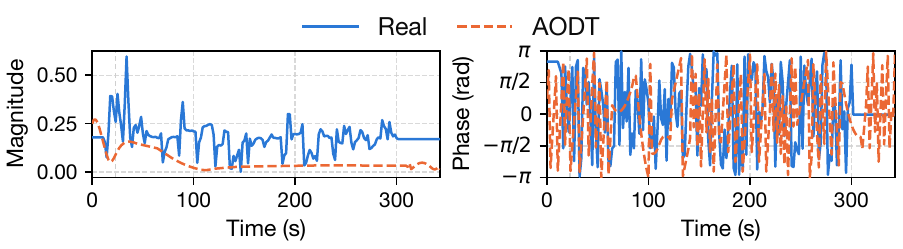}\vspace{-0.1in}
    \caption{Sim-to-real gap of channel coefficients over time.}\vspace{-0.15in}
    \label{fig:01_csi_mag_phase_over_time}
\end{figure}

Fig.~\ref{fig:02_csi_representative_all_subcarriers} presents a sample of the channel magnitude and phase across OFDM subcarriers, while Fig.~\ref{fig:01_csi_mag_phase_over_time} shows the evolution of the channel coefficient for a selected subcarrier over time. In both cases, the simulated channel realizations fail to track the measured channels in either magnitude or phase, indicating that the current ray-tracing-based digital twin cannot accurately reproduce instantaneous channel coefficients despite using the same deployment geometry and mobility traces.

% \begin{figure}[t]
% \centering
% \includegraphics[trim=0 0 0 0 , clip, width=0.95\linewidth]{insight/02_csi_representative_all_subcarriers.pdf}\vspace{-0.15in}
% \caption{Sim-to-real gap of channel coefficients over OFDM subcarriers.}
% \label{fig:02_csi_representative_all_subcarriers}
% \end{figure}

% \begin{figure}[t]
% \centering
% \includegraphics[trim=0 0 0 0 , clip, width=\linewidth]{insight/01_csi_mag_phase_over_time.pdf}\vspace{-0.15in}
% \caption{Sim-to-real gap of channel coefficient over time.}
% \label{fig:01_csi_mag_phase_over_time}
% \end{figure}

\begin{figure}[h]
\centering
\includegraphics[trim=0 0 0 0 , clip, width=1\linewidth]{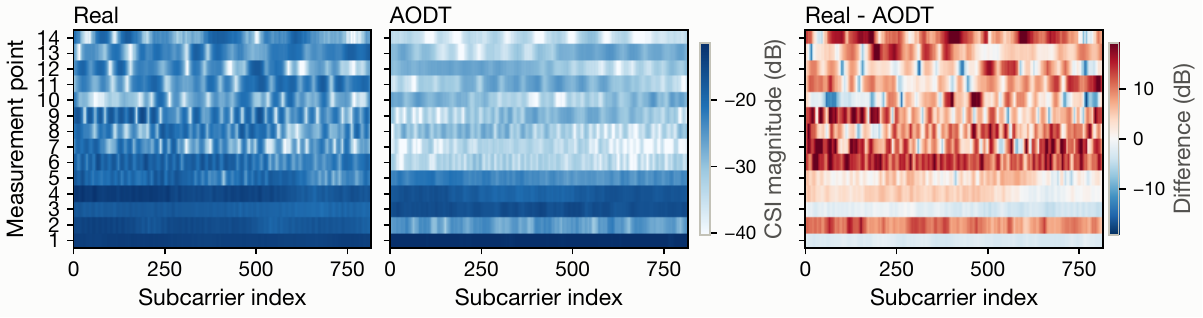}\vspace{-0.1in}
\caption{Sim-to-real gap of channel energy $|H_{t,k}|^2$ at 14 locations.}\vspace{-0.1in}
\label{fig:03_csi_amplitude_heatmaps}
\end{figure}

Fig.~\ref{fig:03_csi_amplitude_heatmaps} further compares the average channel energy across OFDM subcarriers at different measurement locations. For each location, the channel energy of the $k$-th subcarrier is computed as
$
A_k^{\mathrm{dB}}
=
10\log_{10}
\big(
\frac{1}{T}
\sum_{t=1}^{T}
|H_{t,k}|^2
\big)
$.
The figure presents the channel-energy heatmaps measured from the real 5G O-RAN deployment, generated by AODT, and their corresponding differences. 
Consistent with the previous observations, the AODT-generated channels exhibit substantial discrepancies from the real measurements across both measurement locations and OFDM subcarriers. 

\textbf{Network KPIs.}
Since network KPIs reflect the first- and second-order statistical properties of wireless channels rather than instantaneous channel realizations, we ask the following question:
\emph{Can a digital twin faithfully represent a real cellular network in terms of network KPIs such as per-UE throughput and BLER?}

\begin{figure}[t]
\centering
\includegraphics[trim=0 0 0 0 , clip, width=1.02\linewidth]{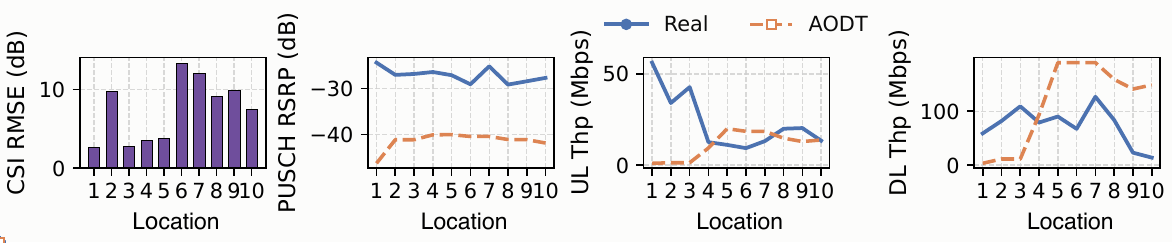}
\includegraphics[trim=0 0 0 0 , clip, width=0.99\linewidth]{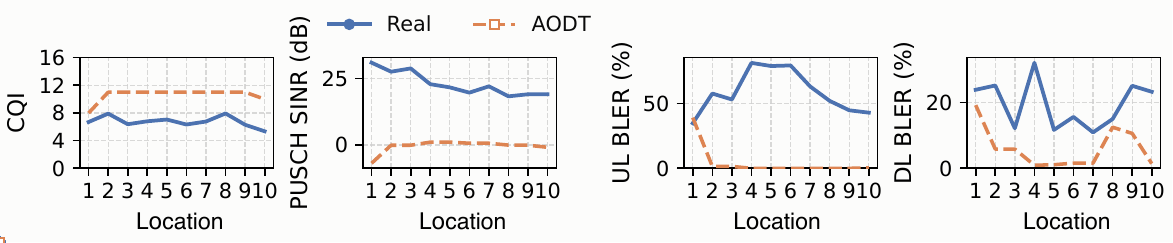}\vspace{-0.1in}
\caption{Sim-to-real gap of network metrics (RSRP, throughput, BLER, SINR).}\vspace{-0.1in}
% \hz{first figure: two curves, not bars}
% \hz{a-axis labels: location (not points)}
\label{fig:04_summary_figure}
\end{figure}

To answer this question, we collect network-level measurements at 788 locations from the real 5G O-RAN deployment and generate the corresponding network performance under identical network configurations and UE trajectories using the digital twin. Table~\ref{tab:network_gap} summarizes the average sim-to-real gap for each network KPI, computed as $(\mathrm{Real}-\mathrm{DT})/\mathrm{Real}$. The results show that the digital twin exhibits substantial discrepancies across all evaluated KPIs, including throughput, CQI, SINR, and BLER. Fig.~\ref{fig:04_summary_figure} and Table~\ref{tab:network_gap} further presents representative measurements at individual locations, illustrating the detailed differences between the digital twin and the real deployment. These results indicate that the current digital twin is unable to faithfully reproduce network-level performance, highlighting the need for systematic optimization to reduce the sim-to-real gap.

% \textbf{Network-Level Metrics.}

% - network metrics is abstractive. they can be viewed as the representative of first- or second-order of wireless channel data rather than the raw wireless channel. 

% - therefore, there is a possibility that the DT can faintfully reflect the real network in terms of network metrics such as throughput, BLER, ..., 

% - because the network metrics are the high-order statistics of wireless channels. 

% - To validate ..., we collect the network performance data at XX locations on the real network and generated the network performance in the same locations with DT. 

% - Table~\ref{} shows the average discrepancy (i.e., (real\_value - dt\_value)/real\_value) of the network metrics. 

% - Our measurements reveal that the sim-to-real gaps are significant for all network metrics.

% - Fig.~\ref{fig:04_summary_figure} presents some instances of our measurements, demonstrating the discrepancy between real and sim results in detail. 

% \hz{add a table to show the overall gap (real-aodt)/real=xx\% for each of the network metrics}.

% \begin{figure}[t]
% \centering
% \includegraphics[trim=0 0 0 0 , clip, width=\linewidth]{insight/05_sim_to_real_comparison.pdf}
% \caption{Sim-to-real gap of network metrics (RSRP, throughput, BLER, SINR).}
% \label{fig:04_summary_figure}
% \end{figure}

\begin{table}[t]
\centering
\caption{Overall sim-to-real gaps of the network-level metrics.}
\label{tab:network_gap}
\resizebox{\columnwidth}{!}{
\begin{tabular}{lccc}
\toprule
\textbf{Metric} &
\textbf{Real Mean} &
\textbf{AODT Mean} &
\textbf{Sim-to-real Gap} \\
\midrule
RSRP (dB)             & $-29.65$ & $-41.25$ & $-39.1\%$ \\
UL Throughput (Mbps)  & $23.80$  & $12.70$  & $46.6\%$ \\
DL Throughput (Mbps)  & $70.20$  & $97.00$  & $-38.2\%$ \\
CQI                   & $6.70$   & $10.61$  & $-58.4\%$ \\
PUSCH SINR (dB)       & $23.23$  & $-0.36$  & $101.5\%$ \\
UL BLER (\%)          & $57.70$  & $4.45$   & $92.3\%$ \\
DL BLER (\%)          & $18.90$  & $6.00$   & $68.3\%$ \\
\bottomrule
\end{tabular}
}\vspace{-0.1in}
\end{table}

% \clearpage
\section{Parameter Optimization for Digital Twin}
\label{Parameter}
% $$f(\theta) = \sum_{\text{link}, t} w_{\text{link},t} \Big[ \big(\hat P_\theta(\text{link},t) - \overline{\hat P_\theta}\big) - \big(P_{\text{meas}}(\text{link},t) - \overline{P_{\text{meas}}}\big) \Big]^2 + \lambda R(\theta)$$

% $\theta$: Vector of material/orientation parameters (e.g., $a$, $c$, $\text{thickness}$, $S$, $k_x$, as well as RU tilt/azimuth)

% $\hat P_\theta(\text{link},t)$: Received power at the $t$-th time instant for the $\text{link}$-th link, calculated from a full AODT simulation run using parameters $\theta$ (derived from CIR/CFR)

% Mean subtraction $\overline{\hat P_\theta}$, $\overline{P_{\text{meas}}}$: Perform "mean-subtracted comparison" as done officially, fitting only the shape rather than the absolute level

% $R(\theta)$: Regularization term, e.g., $R(\theta) = \sum_i (\theta_i - \theta_i^0)^2 / \sigma_i^2$ (Gaussian prior around the default values in the material library to prevent optimization divergence)

% $f \sim \mathcal{GP}(m(\theta), k(\theta,\theta'))$
% Matérn 5/2
% $$k(\theta,\theta') = \sigma_f^2\left(1+\sqrt5,r+\tfrac{5}{3}r^2\right)e^{-\sqrt5,r}, \qquad r = \sqrt{\sum_i (\theta_i-\theta_i')^2/\ell_i^2}$$

Our measurement results reveal substantial discrepancies between the real network and its digital twin. This observation is not surprising, as it is practically impossible to characterize every environmental and hardware detail that influences wireless propagation. In general, the parameters used for digital-twin channel modeling can be divided into two categories: (i) \emph{known parameters}, whose values can be obtained directly from system configurations or the real deployment, including the carrier configuration, base-station settings, environmental layout, deployment geometry, and antenna configuration; and (ii) \emph{uncertain parameters}, whose values cannot be measured or modeled accurately, including material properties, vegetation characteristics, receiver noise levels, and RF-circuit imperfections. Table~\ref{tab:dt_parameters} summarizes these known and uncertain parameters. While the known parameters can be directly aligned with their real-network counterparts, the uncertain parameters must be estimated and calibrated. Optimizing these uncertain parameters is therefore essential for reducing the sim-to-real gap. In this section, we formulate the resulting digital-twin parameter optimization problem.

% Besides the optimization variables, the digital twin also contains a set of known parameters that are directly obtained from the deployment configuration and system specifications. As summarized in Table~\ref{tab:dt_parameters}, these parameters include the radio configuration (e.g., carrier frequency, bandwidth, and transmit power), deployment geometry (e.g., RU location, height, and UE trajectory), environment information (e.g., building layout and vegetation map), and antenna configuration. They remain fixed throughout the optimization process, whereas only the unknown parameter groups are optimized.
% The known DT parameters are directly obtained from the system configuration and deployment information, including the carrier frequency $f_c$, bandwidth $B$, transmit power $P_{\mathrm{tx}}$, subcarrier spacing $\Delta f$, RU position $\mathbf{p}_{\mathrm{RU}}$, RU height $h_{\mathrm{RU}}$, UE trajectory $\mathbf{p}_{\mathrm{UE}}$, building geometry $\mathcal{B}$, vegetation geometry $\mathcal{V}$, scene layout $\mathcal{L}$, number of antennas $N_{\mathrm{ant}}$, antenna array configuration $\mathcal{A}$, and antenna panel model $\mathcal{P}$.

\subsection{Optimization Variables}

% \subsubsection{Digital Twin Parameters}

% \hz{add a table to summarize DT parameters: known parameterrs (anything from the system e.g., base staiton height, tilt direction, azi, ele, ... layout, geometry, ...to), unkonwn parameters (for optimization)}

\begin{table}[t]
\caption{Summary of known and unknown digital twin parameters.}\vspace{-0.1in}
\label{tab:dt_parameters}
\setlength{\tabcolsep}{3pt}
\renewcommand{\arraystretch}{1.08}
\begin{center}
\begin{tabular}{clll}
\toprule
\textbf{Type} &
\textbf{Group} &
\textbf{Physical Meaning} &
\textbf{Parameters} \\
\midrule

\multirow{4}{*}{\makecell{Known\\parameters}}
& $\mathbf{k}_{\mathrm{sys}}$
& System configuration
& $f_c, B, P_{\mathrm{tx}}, \Delta f$ \\

& $\mathbf{k}_{\mathrm{geo}}$
& Deployment geometry
& $\mathbf{p}_{\mathrm{RU}}, h_{\mathrm{RU}}, \mathbf{p}_{\mathrm{UE}}$ \\

& $\mathbf{k}_{\mathrm{env}}$
& Environment layout
& $\mathcal{B}, \mathcal{V}, \mathcal{L}$ \\

& $\mathbf{k}_{\mathrm{ant}}$
& Antenna configuration
& $N_{\mathrm{ant}}, \mathcal{A}, \mathcal{P}$ \\

\midrule

\multirow{5}{*}{\makecell{Uncertain\\parameters}}
& $\boldsymbol{\theta}_{m}$
& Material properties
& $\epsilon_r, \sigma, d, s, \rho_x$ \\

& $\boldsymbol{\theta}_{v}$
& Vegetation properties
& $\eta_a,\eta_f,\eta_d,\eta_s,\eta_e,p_s,\rho_v$ \\

% & $\boldsymbol{\theta}_{\mathrm{R}}$
% & RU orientation
% & $\phi_t,\phi_a,\phi_r$ \\

& $\boldsymbol{\theta}_{n}$
& Receiver noise
& $P_n,\eta_n$ \\

& $\boldsymbol{\theta}_{\mathrm{rf}}$
& RF optimization
& $\Delta_{\mathrm{rf}}^{\mathrm{\mathrm{D}}},
   \Delta_{\mathrm{rf}}^{\mathrm{U}}$ \\

\bottomrule
\end{tabular}
\end{center}

\vspace{0.1ex}

% \parbox{\columnwidth}
{%
\scriptsize
\textit{Notation:}
$f_c$: carrier frequency;
$B$: channel bandwidth;
$P_{\mathrm{tx}}$: transmit power;
$\Delta f$: subcarrier spacing;
$\mathbf{p}_{\mathrm{RU}}$: RU position;
$h_{\mathrm{RU}}$: RU height;
$\mathbf{p}_{\mathrm{UE}}$: UE trajectory;
$\mathcal{B}$: building geometry;
$\mathcal{V}$: vegetation map;
$\mathcal{L}$: scene layout;
$N_{\mathrm{ant}}$: number of antenna elements;
$\mathcal{A}$: antenna array configuration;
$\mathcal{P}$: antenna panel model.
}\vspace{-0.1in}
\end{table}

Define
$
\boldsymbol{\theta} \triangleq \left[ \boldsymbol{\theta}_{\mathrm{m}}, 
\boldsymbol{\theta}_{\mathrm{v}}, 
% \boldsymbol{\theta}_{\mathrm{\mathrm{R}}}, 
\boldsymbol{\theta}_{\mathrm{n}},
\boldsymbol{\theta}_{\mathrm{rf}} \right]
$ 
as the collection of the uncertain parameters of digital twin.
Its elements are explained as follows:

\begin{itemize}[leftmargin=0.15in,itemsep=0.0in]
\item 
$\boldsymbol{\theta}_{\mathrm{m}} \triangleq \left[ \epsilon_r, \sigma, d, s, \rho_x \right]$ 
is the material-related parameters.
Here, $\epsilon_r$ and $\sigma$ denote the relative permittivity and conductivity coefficients, respectively.
$d$ is the slab thickness, $s$ represents the scattering coefficient, and $\rho_x$ is the cross-polarization ratio. 

\item
$\boldsymbol{\theta}_{\mathrm{v}}
\triangleq \left[ \eta_a,\, \eta_f,\, \eta_d,\, \eta_s,\, \eta_e,\, p_s,\,
\rho_v \right]$
is the parameters for modeling vegetation propagation characteristics.
Here, $\eta_a$, $\eta_f$, $\eta_d$, $\eta_s$, and $\eta_e$ denote the vegetation attenuation parameters that characterize the frequency- and depth-dependent propagation loss, $p_s$ denotes the vegetation scattering power factor, and $\rho_v$ represents the cross-polarization ratio of vegetation scattering.
% Furthermore, the geometric orientation of the RU is parameterized by $\boldsymbol{\theta}_{\mathrm{\mathrm{R}}} \triangleq \left[ \phi_t, \phi_a, \phi_r \right]$, where $\phi_t$, $\phi_a$, and $\phi_r$ denote the mechanical tilt, mechanical azimuth, and panel roll angle, respectively. 

\item 
$\boldsymbol{\theta}_{\mathrm{n}} \triangleq \left[ P_n, \eta_n \right]$ is used to model the receiver noise profile, where $P_n$ is the nominal noise power and $\eta_n$ characterizes additional spectral or correlation properties. 

\item 
$\boldsymbol{\theta}_{\mathrm{rf}} \triangleq \left[ \Delta_{\mathrm{rf}}^{\mathrm{\mathrm{D}}}, \Delta_{\mathrm{rf}}^{\mathrm{U}} \right]$
is the RF optimization parameters, where $\Delta_{\mathrm{rf}}^{\mathrm{\mathrm{D}}}$ is the receiver optimization offsets for the UE receiver and 
$\Delta_{\mathrm{rf}}^{\mathrm{U}}$ is for gNB receiver.
\end{itemize}

\begin{comment}

Each individual optimization parameter $\theta_i$ is subject to predefined physical boundary constraints:
\begin{equation}
\theta_i^{\mathrm{L}} \leq \theta_i \leq \theta_i^{\mathrm{U}}, \qquad \forall i \in \{1,\ldots,D\},
\label{eq:parameter_bounds}
\end{equation}
where $D$ denotes the total dimensionality of the parameter space. Consequently, the bounded, feasible optimization space $\Theta \subset \mathbb{\mathrm{R}}^D$ is defined by the Cartesian product:
\begin{equation}
\Theta \triangleq \prod_{i=1}^{\mathrm{D}} \left[ \theta_i^{\mathrm{L}}, \theta_i^{\mathrm{U}} \right].
\end{equation}
\end{comment}

\subsection{Sim-to-Real Gap}

% \hz{for notation, if a symbol is a variable, use italic; if it is not a variable, use mathrm font. For example, the superscribe $^D$ means DT, it should be mathrm. $f$ is frequency index, it should use normal math format.}

\textbf{Physical-Layer Channel.}
Given the parameter vector $\boldsymbol{\theta}\in\Theta$, the digital twin first generates the channel impulse response (CIR) $h^{\mathrm{\mathrm{D}}}(t,\tau;\boldsymbol{\theta})$ based on the ray-tracing formulation, and then converts CIR to the corresponding channel frequency response (CFR) $H^{\mathrm{D}}(t,f;\boldsymbol{\theta})$. 
The corresponding CIR and CFR measured from the real network are denoted by $h^{\mathrm{R}}(t,\tau)$ and $H^{\mathrm{R}}(t,f)$, respectively. Here, $t=1,\ldots,T$ denotes the measurement snapshot (or UE position), $\tau$ is the propagation delay, and $f=1,\ldots,F$ denotes the OFDM subcarrier index. Ideally, the simulated and real CFRs satisfy $H^{\mathrm{D}}(t,f;\theta) = H^{\mathrm{R}}(t,f)$.
The channel discrepancy is
\begin{equation}
G_H(\boldsymbol{\theta}) =\frac{1}{TF}\sum_{t=1}^{T}\sum_{f=1}^{F}\left|H^{\mathrm{D}}(t,f;\boldsymbol{\theta})-H^{\mathrm{R}}(t,f)\right|^2.
\label{channel_1}
\end{equation}
where $T$ and $F$ denote the numbers of measurement snapshots and OFDM subcarriers, respectively.

\textbf{Network KPI.}
Exact reconstruction of instantaneous channel coefficients is not necessary if the digital twin can reproduce their impact on network behavior. 
We therefore quantify network-level fidelity using five representative KPIs, which collectively reflect channel strength, channel variation, and protocol-stack responses. 
For each normalized KPI, we first define its sim-to-real discrepancy as the mean squared difference between the digital-twin and real-network measurements.
For each normalized KPI $m\in\mathcal{M}$,
where 
% \(\mathcal{M}=\{r,q,c,s,b\},\)
$\mathcal M = \{\mathrm{RSRP},\mathrm{THR},\mathrm{CQI},\mathrm{SINR},\mathrm{BLER}\}$,
the discrepancy between the digital twin and the real system is defined as
\vspace{-0.1in}
\begin{equation}
% G_M(\boldsymbol{\theta})
% =
% \frac{1}{T}
% \sum_{t=1}^{T}
% \left(
% m_t^{\mathrm{D}}
% -
% m_t^{\mathrm{R}}
% \right)^2.
G_M(\theta)=
\sum_{m\in\mathcal M}w_m
\frac1T\sum_{t=1}^{T}
\left(m_t^D-m_t^R\right)^2.
\label{KPI_1}
\end{equation}
where $w_m$ denotes the weight assigned to KPI $m$.
Eq.~\ref{channel_1} and Eq.~\ref{KPI_1} quantify the physical-layer and network-level sim-to-real gaps under an assumed one-to-one correspondence between simulated and real observations. Section IV relaxes this assumption and develops a context-aware fidelity objective that accounts for spatial and temporal misalignment.

\section{\pname: Design}
% 0-0-% \subsection{Motivation and overview}

The sim-to-real gap measures defined above assume a one-to-one spatial and temporal correspondence between simulated and real observations. 
In practice, however, localization uncertainty and synchronization errors make such correspondence unavailable. 
\pname therefore seeks a physically plausible digital-twin configuration that captures channel characteristics and reproduces the resulting network behavior without requiring exact point-wise channel reconstruction. 
Achieving this goal requires addressing two key challenges.

\begin{itemize}[leftmargin=0.15in]
\item 
\textbf{Challenge \#1: Fidelity evaluation under spatial and temporal misalignment.}
Misaligned observations make direct sample-wise comparison unreliable. A robust fidelity measure must therefore tolerate alignment uncertainty while preserving the spatial and temporal context of channel and KPI measurements.

To address this challenge, \pname reformulates point-wise matching as a context-aware optimal-transport problem. 
It jointly represents channel and KPI observations, allows simulated and real samples to be softly aligned within local spatial and temporal contexts, and penalizes implausible correspondences. 
This formulation removes the requirement for exact sample-wise alignment while retaining the channel and network characteristics relevant to digital-twin fidelity.
% \item
% \textbf{Challenge \#2:}
% Network KPIs observed at the same location and time are inherently interdependent. 
% For example, SINR affects CQI selection and BLER, which together determine the achieved throughput. 
% Consequently, matching the marginal distribution of each KPI independently may yield a digital twin with accurate individual KPI statistics but unrealistic cross-KPI dependencies.

\item
\textbf{Challenge \#2: Optimization through expensive black-box evaluations.}
For each $\boldsymbol{\theta}\in {\Theta}$, AODT generates site-specific channels and the complete network stack produces the resulting KPI sequence. The mapping from $\boldsymbol{\boldsymbol{\theta}}$ to network behavior has no tractable analytical form, and a single observation of the objective requires an end-to-end execution. The problem is therefore a high-dimensional and evaluation-limited black-box optimization problem.

To address this challenge, \pname builds a cross-layer optimization loop that connects physical parameters to network-level behavior. For each candidate $\boldsymbol{\theta}$, it executes the end-to-end AODT–O-RAN pipeline and feeds the joint channel–KPI discrepancy back to a trust-region Bayesian optimizer, enabling efficient optimization without a differentiable system model.

\end{itemize}

\subsection{Fidelity Reformulation via Optimal Transport}
DTPO constructs the context-aware fidelity objective in three steps: joint channel–KPI representation, local measurement grouping, and context-aware optimal transport. Let \(i\) and \(j\) index digital-twin and real-world observations, respectively. Unlike point-wise matching, the transport formulation allows a matched pair to satisfy \(i\neq j\), enabling soft alignment under spatial and temporal uncertainty.
% Instead of directly optimizing the point-wise objective in Section III, \pname reformulates it into a context-aware transport objective that is robust to spatial and temporal uncertainty.
% We use \(i\) and \(j\) to index the digital-twin and real-world observations, respectively. Although both indices represent measurement snapshots (or UE locations), distinct symbols emphasize that a matched pair is not required to satisfy \(i=j\).

\subsubsection{Channel–KPI representation}
% All channel and KPI dimensions are normalized using fixed robust statistics computed from the real-world optimization measurements.
To ensure comparable contributions from heterogeneous channel and KPI dimensions, all quantities are normalized using robust statistics computed only from the real optimization measurements.
We first generalize the channel discrepancy in Eq.~\eqref{channel_1} from the fixed one-to-one correspondence to an arbitrary candidate pair \((i,j)\). 
we normalize each dimension using robust statistics computed only from the real optimization measurements: \begin{equation}
\widehat H(t,f;\boldsymbol{\theta})
=
\frac{
H(t,f;\boldsymbol{\boldsymbol{\theta}})
}{
\operatorname{scale}
\left(
\left\{
\left|
H^{\mathrm{R}}(t,f)
\right|
\right\}_{t=1,f=1}^{T,F}
\right)+\epsilon_H
},
\end{equation}
where $\operatorname{scale}(\cdot)$ is the interquartile range or median
absolute deviation and \(\epsilon_H>0\) ensures numerical stability.
The corresponding pair-wise channel cost is
\begin{equation}
C_{ij}^{H}(\boldsymbol{\theta})
=
\frac{1}{F}
\sum_{f=1}^{F}
\left|
\widehat H^{\mathrm{D}}(i,f;\boldsymbol{\theta})
-
\widehat H^{\mathrm{R}}(j,f)
\right|^2,
\end{equation}
where \(C_{ij}^{H}(\boldsymbol{\theta})\) measures the channel discrepancy between the \(i\)-th digital-twin snapshot and the \(j\)-th real snapshot across all \(F\) OFDM subcarriers.

Define $\widehat m = \frac{m-\operatorname{median}(m^{\mathrm{R}})}{scale(m^{\mathrm{R}})+\epsilon_m}$,
where $\epsilon>0$. 
Then, for each KPI \(m\in\mathcal M\), the aggregated pair-wise network KPI cost is
\begin{equation}
C_{ij}^{M}(\boldsymbol{\theta})
=
\sum_{m\in\mathcal M}
w_m 
\left(
\widehat m_i^{\mathrm{D}}(\boldsymbol{\theta})
-
\widehat m_j^{\mathrm{R}}
\right)^2.
\end{equation}
We combine the channel and network costs as
\begin{equation}
C_{ij}(\boldsymbol{\theta})
=
\alpha C_{ij}^{H}(\boldsymbol{\theta})
+
\beta C_{ij}^{M}(\boldsymbol{\theta}).
\end{equation}

\subsubsection{Local Measurement Groups}
The measurements are first partitioned into \(N_G\) local groups \(\{\mathcal G_g\}_{g=1}^{N_G}\). For stationary measurements, each group contains observations collected at the same or nearby UE locations. For mobile measurements, each group corresponds to a short contiguous trajectory segment. The grouping is determined before optimization using only location and time information and remains fixed for all candidate parameters \(\boldsymbol{\theta}\).

\subsubsection{Context-aware Transport Cost}
Let $\delta_{ij}^{x}=\frac{\|\boldsymbol p_i^{\mathrm{D}}-\boldsymbol p_j^{\mathrm{R}}\|_2}{\sigma_x}$ and $\delta_{ij}^{t}=\frac{|t_i^{\mathrm{D}} - t_j^{\mathrm{R}}|}{\sigma_t}$ denote the normalized spatial distance and normalized temporal distance, respectively. $\boldsymbol p_i^{\mathrm{D}}$ and $\boldsymbol p_j^{\mathrm{R}}$ are the locations of the digital-twin and real-world UEs, respectively, $t_i^{\mathrm{D}}$ and $t_j^{\mathrm{R}}$ are the corresponding measurement timestamps, and $\sigma_x$ and $\sigma_t$ denote the characteristic scales of spatial localization uncertainty and temporal synchronization uncertainty, respectively. The pairwise transport cost is defined as
\begin{equation}
\label{eq:transport_cost}
\widetilde C_{ij}(\boldsymbol{\theta})
=
C_{ij}(\boldsymbol{\theta})
+
\lambda_x(\delta_{ij}^{x})^2
+
\lambda_t(\delta_{ij}^{t})^2,
\end{equation}
where $\lambda_x,\lambda_t\ge0$ are the corresponding penalty weights.
This cost measures the channel–KPI discrepancy between two candidate observations while penalizing spatially or temporally implausible correspondences.

Let \(\widetilde{\boldsymbol C}_g(\boldsymbol{\theta})=[\widetilde C_{ij}(\boldsymbol{\theta})]\) denote the context-aware cost matrix for local group \(g\). Suppose that group \(g\) contains \(n_g^{\mathrm{D}}\) digital-twin observations and \(n_g^{\mathrm{R}}\) real observations. We assign uniform empirical masses to the two observation sets, i.e., \(a_{g,i}=1/n_g^{\mathrm{D}}\) and \(b_{g,j}=1/n_g^{\mathrm{R}}\), and denote the corresponding mass vectors by \(\boldsymbol a_g\) and \(\boldsymbol b_g\).
A feasible transport plan belongs to
\[
\mathcal U(\boldsymbol a_g,\boldsymbol b_g)
=
\left\{
\boldsymbol P_g\geq0:
\boldsymbol P_g\boldsymbol1=\boldsymbol a_g,\;
\boldsymbol P_g^{\mathsf T}\boldsymbol1=\boldsymbol b_g
\right\},
\]where \(\boldsymbol P_g=[P_{ij}^{g}]\), and \(P_{ij}^{g}\) represents the mass transported from the \(i\)-th digital-twin observation to the \(j\)-th real observation. 
\pname evaluates the discrepancy of group \(g\) using entropically regularized optimal transport \cite{cuturi2013sinkhorn}:
\begin{equation}
W_{\epsilon,g}(\boldsymbol{\theta})
=
\min_{\mathbf P_g\in\mathcal U}
\sum_{i,j}
P_{ij}^{(g)}
\left[
\widetilde C_{ij}(\boldsymbol{\theta})
+
\epsilon\left(\log P_{ij}^{(g)}-1\right)
\right],
\end{equation}
where parameter \(\varepsilon>0\) controls the entropy regularization. A smaller \(\varepsilon\) produces a sparser transport plan that approaches a deterministic correspondence, whereas a larger \(\varepsilon\) produces a smoother plan that tolerates greater alignment uncertainty. The optimization can be solved efficiently using Sinkhorn iterations.
The overall transport-based discrepancy is obtained by aggregating all local groups:
\begin{equation}
G_{\mathrm{OT}}(\boldsymbol{\theta})
=
\sum_{g=1}^{N_G}
\omega_gW_{\varepsilon}^{g}(\boldsymbol{\theta}),
\qquad
\sum_{g=1}^{N_G}\omega_g=1,    
\end{equation}
where \(\omega_g\) is the weight assigned to group \(g\). 
Eq.~(8) jointly evaluates physical-layer channel fidelity and network-level KPI fidelity. The spatial and temporal penalties in \(\widetilde C_{ij}(\boldsymbol{\theta})\) discourage unrealistic correspondences while allowing nearby observations to be softly aligned.
When the transport plan is restricted to the identity correspondence \(P_{ij}^{g}=0\) for \(i\neq j\), the transport term reduces to the point-wise objective in , up to the entropy regularization. 
Consequently, \pname replaces deterministic point-wise matching with context-aware soft alignment while remaining fully compatible with the original objective in Section \ref{Parameter}.

\subsection{Closed-Loop Optimization}
\label{subsec:trust_region_bo}

% \hz{why is it closed-loop?}

Evaluating \(G_{\mathrm{OT}}(\boldsymbol{\theta})\) requires an end-to-end execution of the AODT–OCUDU pipeline, and its mapping from the optimization parameters to the resulting channel and network behavior has no tractable analytical form. Digital-twin optimization is therefore an expensive, evaluation-limited black-box optimization problem. \pname addresses this challenge through a budget-aware closed loop that integrates trust-region Bayesian optimization~\cite{yan2025anti} with site-specific channel generation and full-stack network execution. Each candidate configuration is evaluated based on its induced channel and network behavior, and the resulting context-aware fidelity score is fed back to guide subsequent parameter search. This end-to-end coupling is the central contribution of the closed-loop design.

\subsubsection{Surrogate-Guided Trust-Region Search}
\pname employs TuRBO as its outer black-box optimizer. For each scalar optimization parameter \(\theta_q\) in \(\boldsymbol{\theta}\), let \(\theta_q^{\mathrm L}\) and \(\theta_q^{\mathrm U}\) denote its physical lower and upper bounds, respectively. We map it to the unit interval as
\vspace{-0.1in}
\begin{equation}
\vspace{-0.05in}
x_q=
\frac{\theta_q-\theta_q^{\mathrm L}}
{\theta_q^{\mathrm U}-\theta_q^{\mathrm L}},
\qquad x_q\in[0,1].
\end{equation} 
The resulting normalized parameter vector is denoted by \(\mathbf x\). 
\pname employs TuRBO \cite{eriksson2019turbo} as its outer black-box optimizer. Starting from \(N_{\mathrm{init}}\) Sobol configurations, it fits an ARD Matérn-\(5/2\) Gaussian-process surrogate to the evaluated parameter–objective pairs and selects new candidates via Thompson sampling within an adaptive trust region. The trust region expands after consecutive improvements and contracts after consecutive unsuccessful evaluations; the search restarts when a further contraction would reduce its length below \(L_{\min}\). Optimization continues until the end-to-end evaluation budget \(B\) is exhausted, with all search settings reported in Section V.
% \cite{eriksson2019scalable} 

\begin{algorithm}[t]
\caption{DTPO Closed-Loop optimization}
\label{alg:dtpo}
\begin{algorithmic}[1]
\Require Real-world measurements $\mathcal{R}$, parameter space $\Theta$,
\(N_{\mathrm{init}}\), \(N_{\mathrm{rep}}\), evaluation budget \(N_{\mathrm{eval}}\)
\Ensure Calibrated parameters $\boldsymbol{\theta}^{\star}$

\State Compute fixed normalization statistics from $\mathcal{R}$
\State Initialize $\mathcal{D} \gets \varnothing$, \(n\leftarrow1\), and \(N_{\mathrm{used}}\leftarrow0\).

\While{\(N_{\mathrm{used}}+N_{\mathrm{rep}}\leq N_{\mathrm{eval}}\)}
    \State Select \(\mathbf x^{(n)}\) using Sobol sampling if \(n\leq N_{\mathrm{init}}\); 
    \State Otherwise, use TuRBO.
    \State Map $\boldsymbol{x}^{(n)}$ to
    $\boldsymbol{\theta}^{(n)} \in \Theta$
    \State Execute the AODT--network pipeline
    $N_{\mathrm{rep}}$ times
    \State Compute the average transport objective $y_n$
    \State Update \(N_{\mathrm{used}}\leftarrow N_{\mathrm{used}}+N_{\mathrm{rep}}\).
    \State Update
    $\mathcal{D}
    \gets
    \mathcal{D}
    \cup
    \{(\boldsymbol{x}^{(n)},y_n)\}$
    \State Update TuRBO using $\mathcal{D}$ and update TuRBO
    \State $n \leftarrow n+1$
\EndWhile

\State \Return
$\boldsymbol{\theta}^{\star}
=
\boldsymbol{\theta}^{(\arg\min_n y_n)}$

% $\boldsymbol{\theta}^{\star} = 
% \boldsymbol{\theta}^{(n^\star)},
% % \qquad
% n^\star=\arg\min_{1\leq k<n}y_k.$

\end{algorithmic}
\end{algorithm}

\subsubsection{End-to-End Evaluation and Feedback}

As summarized in Algorithm 1, at iteration \(n\), TuRBO proposes a normalized candidate \(\mathbf x^{(n)}\), which is mapped to the corresponding physical parameter vector \(\boldsymbol{\theta}^{(n)}\). AODT generates site-specific wireless channels using \(\boldsymbol{\theta}^{(n)}\), and these channels are injected into the complete network stack to produce the corresponding KPI observations. DTPO then evaluates the candidate using the context-aware transport objective in Eq. (9).
To account for run-to-run variation in the end-to-end pipeline, each candidate is evaluated over \(N_{\mathrm{rep}}\) executions using the same \(\boldsymbol{\theta}^{(n)}\). The objective supplied to TuRBO is
\vspace{-0.05in}
\begin{equation}
y_n=
\frac{1}{N_{\mathrm{rep}}}
\sum_{\nu=1}^{N_{\mathrm{rep}}}
G_{\mathrm{OT}}^{(\nu)}
\left(\boldsymbol{\theta}^{(n)}\right).
\end{equation}
The evaluated pair \((\mathbf x^{(n)},y_n)\) is added to the observation set and used to update the Gaussian-process surrogate and trust region. Each pipeline execution counts toward the budget \(B\). When the budget is exhausted, DTPO returns
$\boldsymbol{\theta}^{\star}
=
\boldsymbol{\theta}^{(n^\star)}$,
where
$n^\star=\arg\min_n (y_n)$
as the calibrated configuration.

% \clearpage

\section{Experimental Evaluation}
\begin{figure}[t]
\centering
\includegraphics[trim=0 0 0 0 , clip, width=\linewidth]{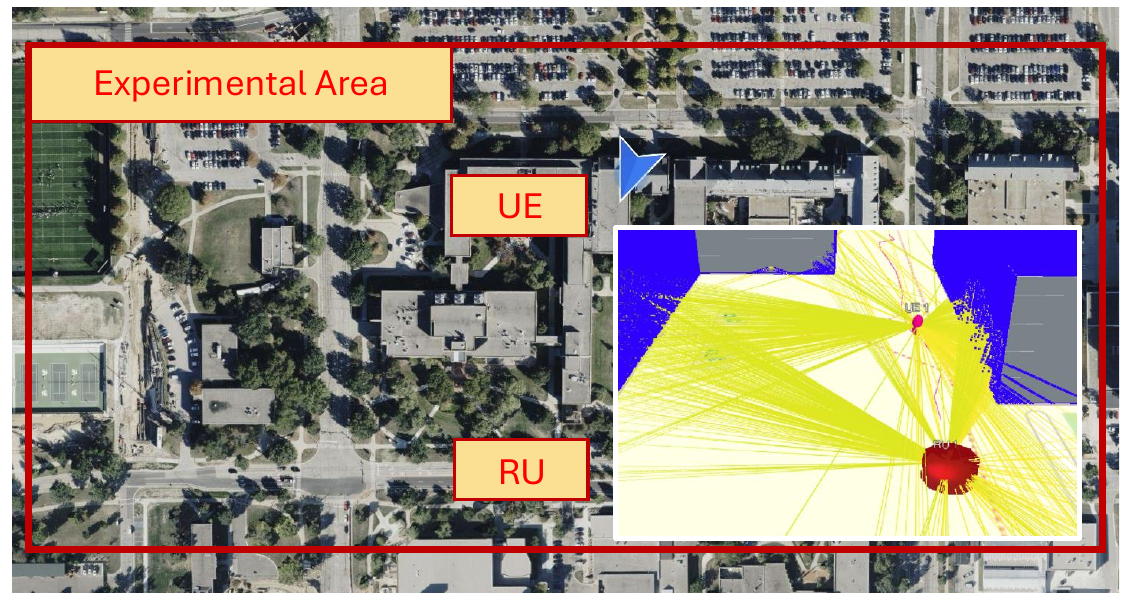}\vspace{-0.1in}
\caption{Experimental deployment and corresponding digital twin scenario.}\vspace{-0.1in}
\label{fig:area}
\end{figure}

% \begin{itemize}
%     \item Q1: How Much Can \pname Improve Fidelity? 
%     % (\S\ref{Main_Results})
%     \item Q2: Why Does \pname Work? 
%     % (\S\ref{Ablation Studies})
%     \item Q3: Does \pname Improve AI-RAN Task Transferability? 
%     % (\S\ref{Case_Study})
% \end{itemize}

% \phyan{phyan: 
% Message 1: Channel fidelity is not equal to network fidelity.
% Message 2: Accurate reconstruction of instantaneous wireless channels is not necessary for reproducing network behavior.
% Message 3: DTPO consistently produces the highest digital twin fidelity from both the channel level and the network level, and this improvement generalizes across different deployment scenarios.
% }

\subsection{Implementation}

We conduct experiments using the 5G O-RAN deployment described in Section~II. Fig.~\ref{fig:area} shows the experimental deployment and its corresponding digital-twin scenario. UE trajectories are recorded in GPX format and replayed in the digital twin. To improve the site-specific AODT environment, vegetation locations are extracted from aerial imagery, mapped to geographic coordinates, and incorporated into the 3D scene.

With the deployment and digital-twin environment established, we next summarize the implementation settings of \pname.
We apply IQR-based normalization with \(\epsilon_H=\epsilon_m=10^{-6}\), and use equal channel--network weights \(\alpha=\beta=0.5\), equal KPI weights \(w_m=1/|\mathcal M|\), and equal group weights \(\omega_g=1/N_G\). Stationary measurements collected at the same location form one local group, while mobile measurements are divided into non-overlapping 2-s windows; \(N_G\) denotes the total number of groups produced by this fixed preprocessing rule. We set \(\sigma_x=5\) m, \(\sigma_t=0.5\) s, \(\lambda_x=\lambda_t=0.1\), and the entropic regularization coefficient to \(0.05\).
\pname evaluates 160 configurations, including 32 Sobol-initialized configurations, using an ARD Matérn-5/2 kernel and Thompson sampling. 
We set the TuRBO parameters to
\((L_{\mathrm{init}},L_{\min},L_{\max},\tau_{\mathrm{succ}},\tau_{\mathrm{fail}})
=(0.8,2^{-7},1.6,10,16)\), restarting the trust region when \(L<L_{\min}\).
Each configuration is evaluated three times, resulting in 480 end-to-end AODT--OCUDU executions.

% With the deployment and digital-twin environment established, we next summarize the implementation settings of \pname. We apply IQR-based normalization with \(\epsilon_H=\epsilon_m=10^{-6}\). Stationary measurements collected at the same location form one local group, while mobile measurements are divided into non-overlapping 2-s windows. We set the spatial and temporal scales to \(\sigma_x=5\) m and \(\sigma_t=0.5\) s, respectively, with \(\lambda_x=\lambda_t=0.1\) and an entropic regularization coefficient of \(0.05\). \pname evaluates 160 configurations, including 32 Sobol-initialized configurations, using an ARD Matérn-5/2 kernel and Thompson sampling. Each configuration is evaluated three times, resulting in 480 end-to-end AODT–OCUDU executions.

% \begin{figure}[t]
% \centering
% \includegraphics[trim=0 0 0 0 , clip, width=0.95\linewidth]{insight/01_csi_mean_subcarrier.pdf}
% \caption{Comparison of Mean CSI Magnitude and Phase Across Measurement Points}
% \label{fig:}
% \end{figure}

\begin{figure}[t]
\centering
\includegraphics[trim=0 0 0 0 , clip, width=1\linewidth]{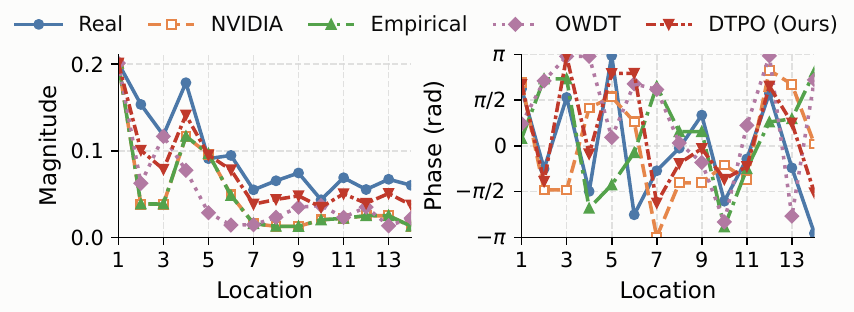}\vspace{-0.1in}
\caption{Comparison of channel coefficients at 13 measurement locations.}\vspace{-0.1in}
\label{fig:magnitude_phase_four_method}
\end{figure}

% \begin{figure}[t]
% \centering
% \includegraphics[trim=-130 0 0 0 , clip, width=\linewidth]{evaluation/sim_to_real_throughput_comparison_four_way.pdf}
% \caption{}
% \label{fig:}
% \end{figure}

\begin{figure}[t]
\centering
\includegraphics[trim=5 0 0 0 , clip, width=1.02\linewidth]{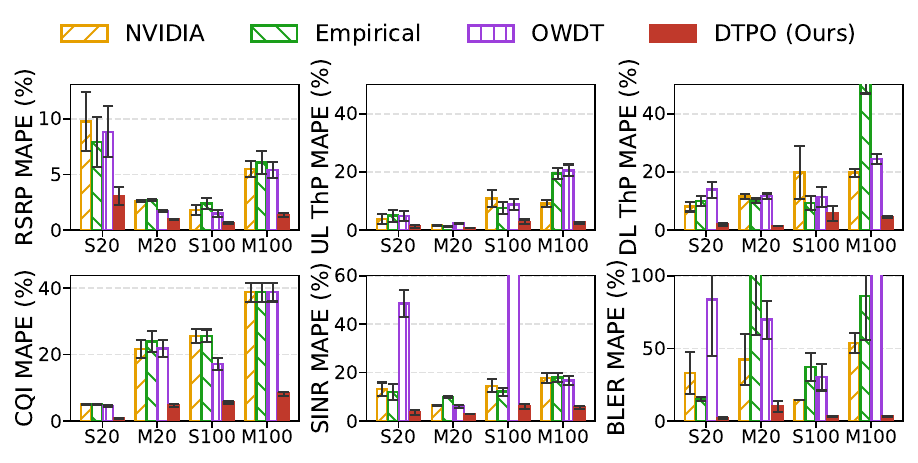}\vspace{-0.1in}
\caption{Average sim-to-real gap measured in four network scenarios.}\vspace{-0.1in}
\label{fig:rmse_comparison_four_method}
\end{figure}

\subsection{Comparison Baselines}
\begin{itemize}[leftmargin=0.15in]
\item \textbf{NVIDIA AODT Calibration \cite{nvidia_aodt_docs}:} The method formulates calibration as a physics-based inverse optimization problem, where the EM ray-tracing engine is treated as a fixed forward model while a set of scene parameters are iteratively adjusted to minimize the discrepancy between simulated and measured radio propagation. 

\item \textbf{Element-Wise Manual Calibration (EWMC) \cite{10746401}:} In this method, each component of the digital twin is calibrated individually by manually adjusting its parameters according to engineering knowledge and field measurements to minimize the RSRP discrepancy between the digital twin and the real network measurement.

\item \textbf{Open Wireless Digital Twin (OWDT) \cite{11196760}:} This is an end-to-end 5G digital twin that combines OpenAirInterface and deterministic ray tracing to emulate UE mobility and wireless signal propagation.

\end{itemize}

\begin{table}[t]
\centering
\caption{Sim-to-real gap of network KPIs for different configurations.}
\label{tab:optimization_result}
\setlength{\tabcolsep}{8pt}
\renewcommand{\arraystretch}{0.95}
\footnotesize
\begin{tabular}{lccccc}
\toprule
\textbf{Metric} &
S20 &
M20 &
S100 &
M100 &
\textbf{Mean} \\
\midrule
RSRP                  & $4.43$ & $0.75$  & $0.63$ & $1.29$ & $1.77$ \\
UL Throughput         & $1.05$ & $0.41$  & $2.64$ & $2.40$ & $1.63$ \\
DL Throughput         & $2.03$ & $1.30$  & $4.75$ & $4.02$ & $3.02$ \\
CQI                   & $0.89$ & $5.77$  & $6.62$ & $8.76$ & $5.51$ \\
PUSCH SINR
& $4.74$ & $3.95$ & $6.83$ & $9.98$ & $6.38$ \\

UL BLER
& $5.59$ & $9.71$ & $2.94$ & $2.82$ & $5.27$ \\
DL BLER               & $0.48$ & $17.97$ & $0.51$ & $0.42$ & $4.85$ \\
\bottomrule
% \multicolumn{5}{l}{\footnotesize \textit{Notation:} All values are reported as MAPE (\%).}\vspace{-0.1in}
\end{tabular}\vspace{-0.15in}
\end{table}

\begin{figure*}[t]
    \begin{minipage}[t]{0.66\linewidth}
    \centering
        \includegraphics[trim=2 2 0 0, clip, width=1\linewidth]{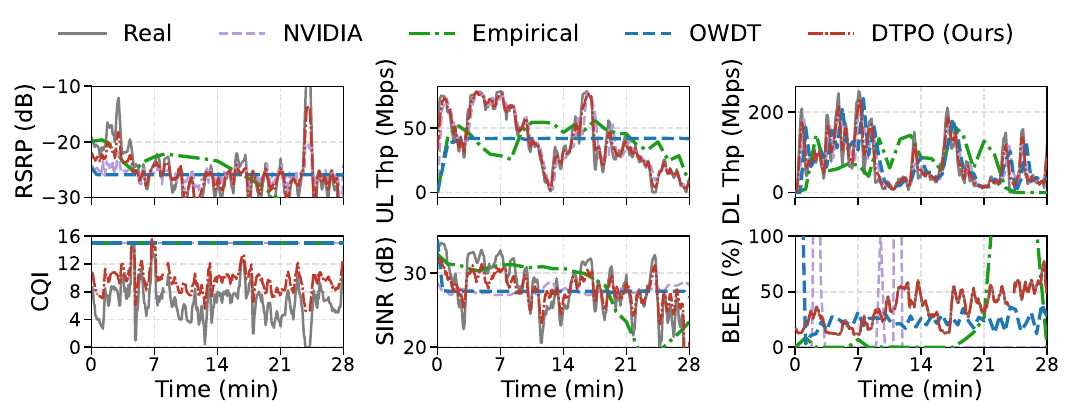}\vspace{-0.1in}
        \caption{Time-series comparison of real and simulated network KPIs during continuous UE mobility.}\vspace{-0.1in}\vspace{-0.15in}
        % \hz{are the locations consecutive? If not, use bars not lines.}
        \label{fig:kpm_mobile_gap}
    \end{minipage}
    \hfill
    \begin{minipage}[t]{0.31\linewidth}
        \centering
        \includegraphics[
            trim=0 0 0 0,
            clip,
            width=0.92\linewidth
        ]{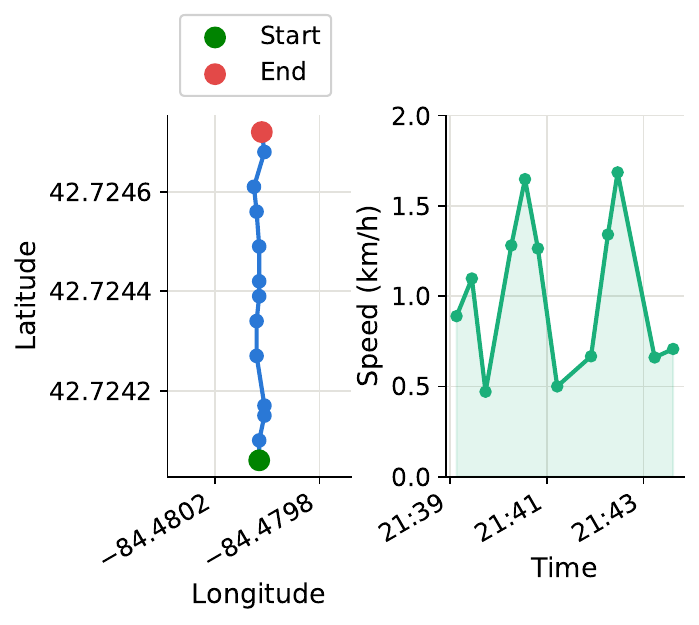}\vspace{-0.1in}
        \caption{UE mobility trajectory and speed profile.}\vspace{-0.15in}
        \label{fig:trajactory}
    \end{minipage}
    \vspace{-0.1in}
\end{figure*}

\vspace{-0.1in}
\subsection{Measurement Scenarios}
To evaluate the proposed optimization framework, experiments are conducted under four representative scenarios: Stationary-20MHz (\textbf{S20}), Mobile-20MHz (\textbf{M20}), Stationary-100MHz (\textbf{S100}), and Mobile-100MHz (\textbf{M100}). All experiments are conducted in the same outdoor area using the same carrier frequency and otherwise identical radio configurations.
In the stationary scenarios, the UE remains at each predefined location for approximately 20~s while CSI and network KPIs are collected.
In the mobile scenarios, the UE continuously follows a predefined trajectory across the deployment area. For each scenario, we collect measurements for three hours at 100-ms intervals, yielding 108,000~samples per scenario and 432,000~samples in total. This setup allows us to evaluate \pname under different mobility and bandwidth conditions.

% \begin{figure*}[t]
% \centering
% \includegraphics[trim=0 0 0 0 , clip, width=\linewidth]{evaluation/sim_to_real_calibration_comparison_four_way.pdf}
% \caption{Sim-to-real gap of network KPIs across different measurement locations.}
% \hz{are the locations consecutive? If not, use bars not lines.}
% \label{fig:network_KPIs_four_method}
% \end{figure*}

\subsection{Channel-Level Fidelity} As shown in Fig.~\ref{fig:magnitude_phase_four_method}, none of the evaluated methods can perfectly reproduce the measured CSI. Nevertheless, \pname achieves the closest overall agreement with the real-world measurements, outperforming all baselines.

\subsection{Network-Level Fidelity}
Fig.~\ref{fig:kpm_mobile_gap} compares the network KPIs produced by different digital twins during the mobile experiment, whose UE trajectory and speed are shown in Fig.~\ref{fig:trajactory}. \pname consistently tracks the real-world RSRP, CQI, SINR, BLER, and UL/DL throughput more closely than the baselines. This result shows that \pname reproduces not only aggregate KPI statistics but also time-varying network KPIs under UE mobility.

Fig.~\ref{fig:rmse_comparison_four_method} compares the network-level sim-to-real gaps across the four measurement scenarios. \pname consistently achieves lower MAPE than the baselines across the evaluated KPIs. 
As detailed in Table~\ref{tab:optimization_result}, \pname achieves
mean MAPEs of 1.77\% for RSRP, 2.33\% for throughput, 5.51\%
for CQI, 6.38\% for PUSCH SINR, and 5.06\% for BLER, where
the throughput and BLER results are averaged across the uplink
and downlink.
Except for downlink BLER in M20, all scenario-specific errors remain below 10\%. These results show that, despite the residual CSI mismatch, DTPO accurately reproduces network-level behavior across different mobility and bandwidth conditions.

% \subsection{Ablation Studies}
% \label{Ablation Studies}

\subsection{Application-layer Fidelity}

We evaluate two representative AI-RAN tasks: supervised throughput prediction and reinforcement-learning-based network slicing. For each task, models or policies are trained using data or interactions from the uncalibrated AODT, baseline-calibrated digital twins, the \pname-optimized AODT, and the real network. They are then evaluated, without fine-tuning, on the same real-world UE trajectories and locations excluded from training. The real-trained counterpart serves as an oracle reference for assessing how \pname narrows the performance gap between simulation-trained and real-trained models.

\subsubsection{Use\;Case\;1: Supervised Learning for Throughput Prediction}
\label{Case_Study}

% We first consider supervised throughput prediction to examine whether  \pname-improved digital-twin fidelity preserves the mapping from channel and network observations to end-to-end throughput.
% \newline
% \textbf{Task Formulation:}
We consider a supervised throughput-prediction task under simultaneous uplink and downlink full-buffer UDP traffic. At each measurement interval \(t\), the system collects a feature vector \(\mathbf{x}_t\) containing channel- and network-level observations, with the corresponding uplink and downlink throughput represented by \(\mathbf{y}_t=[y_t^{\mathrm{UL}},y_t^{\mathrm{DL}}]\). The objective is to learn the temporal mapping from network observations to end-to-end throughput.

\textbf{Method:}
We employ a lightweight LSTM \cite{habib2024transformer} followed by fully connected layers to capture the temporal relationship between network observations and throughput. Let \(\mathbf{X}_t=[\mathbf{x}_{t-L+1},\ldots,\mathbf{x}_t]\) denote an input sequence of length \(L\). The predicted throughput is
$\widehat{\mathbf{y}}_t=f_{\phi}(\mathbf{X}_t)$,
where \(\phi\) denotes the model parameters. The predictor is trained by minimizing the mean squared error between predicted and simulated throughput. After training, it is applied directly to real-world measurements without additional fine-tuning. Performance is evaluated using RMSE, MAE, and \(R^2\).

\begin{figure}[t]
\centering
\includegraphics[trim=0 0 0 0 , clip, width=1\linewidth]{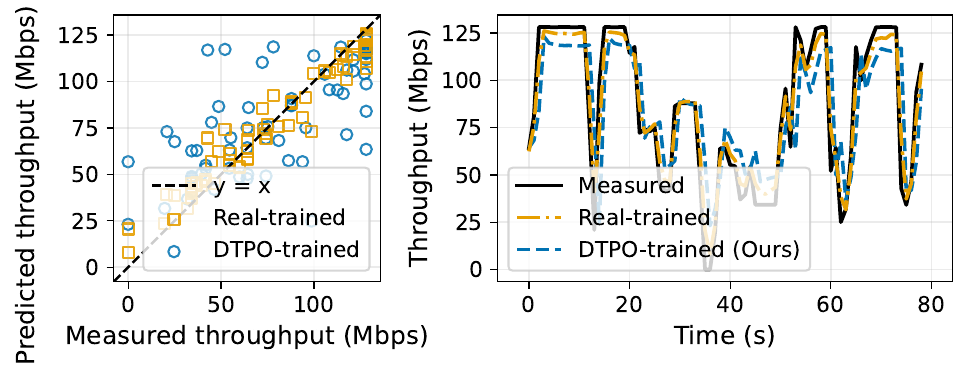}\vspace{-0.1in}
\caption{Generalization of supervised learning trained using \pname.}\vspace{-0.15in}
\label{fig:prediction}
\end{figure}

\textbf{Performance: }Fig.~\ref{fig:prediction} shows that the predictor trained on \pname-calibrated data transfers effectively to the real deployment. In the left panel, the predictions cluster around the ideal \(y=x\) line, indicating high accuracy and limited sim-to-real bias. The right panel shows that the predicted time series closely tracks the measured throughput, capturing both long-term trends and short-term fluctuations. These results demonstrate that \pname preserves the channel-to-throughput relationship required to reduce the sim-to-real prediction gap.

\subsubsection{Use Case 2: Reinforcement Learning for Network Slicing}

To evaluate sim-to-real policy transfer under closed-loop control, we study a network-slicing task in which a Near-RT RIC allocates \(N_{\mathrm{PRB}}\) physical resource blocks among eMBB, URLLC, and mMTC slices. At each decision interval \(t\), the RIC observes the current network state and determines the PRB allocation ratio for each slice.

The network state \(\mathbf{s}_t\) includes RSRP, CQI, SINR, BLER, traffic demand, queue length, and slice-level resource utilization. The action \(\mathbf{a}_t=(a_t^{\mathrm{eMBB}},a_t^{\mathrm{URLLC}},a_t^{\mathrm{mMTC}})\) specifies the continuous PRB allocation ratios, subject to \(\sum_k a_t^k=1\). The agent maximizes the expected discounted return \(J(\pi)=\mathbb{E}_{\pi}[\sum_{t=0}^{T}\gamma^tR_t]\), where \(\gamma\in[0,1)\) is the discount factor. The instantaneous reward is
$R_t=\frac{1}{|\mathcal U_t|}\sum_{u\in\mathcal U_t}
\left[
\frac{\eta}{1+n_{t,u}}
-\rho\psi_q(q_{t,u})
-\xi\psi_d(d_{t,u})
\right]$,
where \(\psi_q(q_{t,u})=((\bar q_{t,u}-q_{t,u})/\bar q_{t,u})^+\) and \(\psi_d(d_{t,u})=((d_{t,u}-\bar d_{t,u})/\bar d_{t,u})^+\) penalize throughput and delay violations, respectively. Here, \(\mathcal U_t\) is the set of active UEs; \(q_{t,u}\), \(d_{t,u}\), and \(n_{t,u}\) denote the achieved throughput, queuing delay, and allocated PRBs of UE \(u\); and \(\bar q_{t,u}\) and \(\bar d_{t,u}\) are its QoS targets. The weights \(\eta\), \(\rho\), and \(\xi\) balance resource efficiency, throughput satisfaction, and delay satisfaction.

\textbf{Method.}
Because the PRB allocation ratios form a continuous action space, we train the slicing policy using Proximal Policy Optimization (PPO) \cite{yan2025near}. 
The policy network maps the current network state to the allocation ratios of the three slices. 
Separate PPO agents with identical architectures and training configurations are trained in each digital-twin environment and the real network. 
The simulation-trained policies are then deployed directly on the real 5G testbed without fine-tuning.

\begin{figure}[t]
\centering
\includegraphics[trim=6 0 6 0 , clip, width=1.02\linewidth]{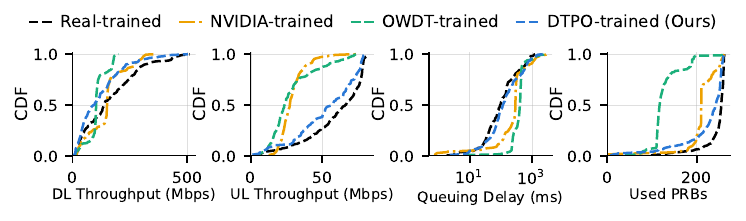}\vspace{-0.1in}
\caption{Real-World KPI Distribution of DT-Trained RL Policies.}\vspace{-0.1in}
\label{fig:gnb_metrics_cdf}
\end{figure}

\begin{figure}[t]
\centering
\includegraphics[trim=0 0 0 0 , clip, width=1\linewidth]{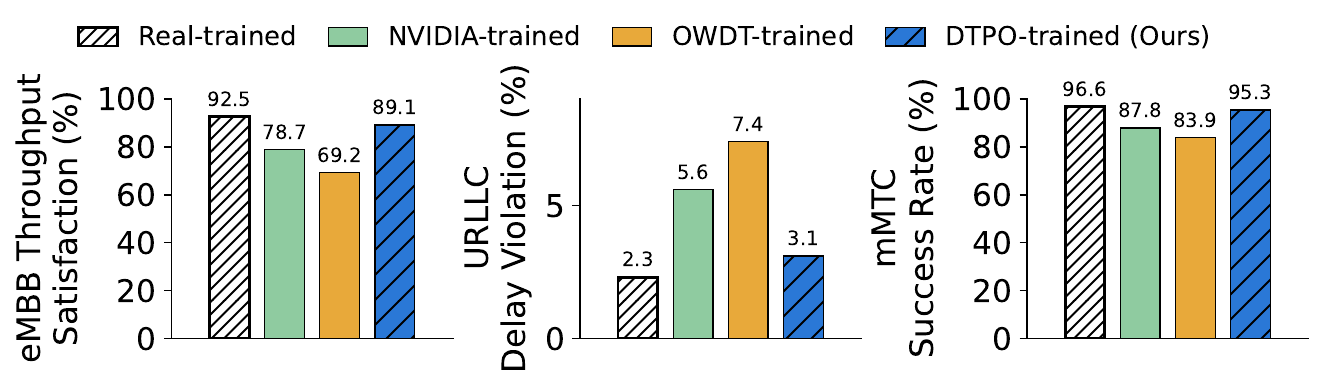}\vspace{-0.1in}
\caption{Real-World Slice QoS Performance of DT-Trained RL Policies.}\vspace{-0.15in}
\label{fig:qos_slicing}
\end{figure}

\textbf{Performance.}
Figs.~\ref{fig:gnb_metrics_cdf} and~\ref{fig:qos_slicing} show that the PPO policy trained in the \pname-calibrated digital twin transfers effectively to the real-world testbed. As shown in Fig.~\ref{fig:qos_slicing}, the \pname-trained policy achieves 89.1\% eMBB throughput satisfaction and a 95.3\% mMTC success rate, compared with 92.5\% and 96.6\% for the real-trained reference. Its URLLC delay-violation rate increases only modestly, from 2.3\% to 3.1\%. Fig.~\ref{fig:gnb_metrics_cdf} further shows closely aligned distributions of uplink and downlink throughput, queuing delay, and PRB utilization under the two policies. Although the \pname-trained policy produces slightly lower throughput and higher queuing delay, it generally uses fewer PRBs, indicating a more conservative allocation strategy. Overall, these results demonstrate that \pname preserves the network dynamics required for transferable slicing policies and substantially reduces the sim-to-real performance gap.

% \begin{table*}[t]
% \centering
% \caption{Cross-layer sim-to-real gaps after DTPO calibration.
% Network-layer values are averaged over the four evaluated scenarios.
% Smaller gap magnitudes indicate higher fidelity.}
% \label{tab:cross_layer_gap}
% \small
% \begin{tabular}{llcc}
% \toprule
% \textbf{Level} &
% \textbf{Metric} &
% \textbf{Absolute Gap} $\downarrow$ &
% \textbf{Percentage Gap} $\downarrow$ \\
% \midrule

% \multirow{3}{*}{Channel}
% & Channel magnitude
% & 0.0239
% & 5.10\% \\
% & Channel phase
% & 0.93 rad ($53.2^\circ$)
% & 29.5\% \\
% & Complex channel coefficient
% & 0.090
% & 71.5\% \\
% \midrule

% \multirow{7}{*}{Network}
% & RSRP
% & 7.02 dB
% & 1.77\% \\
% & UL throughput
% & 3.97 Mbps
% & 1.63\% \\
% & DL throughput
% & 17.12 Mbps
% & 3.02\% \\
% & CQI
% & 2.09
% & 5.51\% \\
% & PUSCH SINR
% & 4.17 dB
% & 0.87\% \\
% & BLER
% & 4.15 pp
% & 2.04\% \\
% & Mean over six KPIs
% & N/A
% & 2.47\% \\
% \midrule

% \multirow{6}{*}{Application}
% & Throughput-prediction MAE
% & $+11.83$ Mbps
% & 175.98\% \\
% & Throughput-prediction RMSE
% & $+16.26$ Mbps
% & 180.74\% \\
% & Throughput-prediction $R^2$
% & $-0.3671$
% & 38.78\% \\
% & eMBB throughput satisfaction
% & $-3.4$ pp
% & 3.68\% \\
% & URLLC delay-violation rate
% & $+0.8$ pp
% & 34.78\% \\
% & mMTC success rate
% & $-1.3$ pp
% & 1.35\% \\
% \bottomrule
% \end{tabular}
% \end{table*}

% Environment A: Indoor Office

% Environment B: Hallway

% Environment C: Outdoor Campus

% Scenario A: Static UEs

% Scenario B: Mobile UEs

% Scenario C: Different Traffic Mix

% \clearpage

% \vspace{-0.1in}
\section{Related Work}

\textbf{Wireless Digital Twin Construction and Validation.}
Wireless digital twins (DTs) have emerged as a promising platform for network planning, experimentation, and AI development. Early studies established the architectural principles and practical requirements of 6G digital twin networks \cite{10148936}. Subsequent platforms have realized end-to-end O-RAN DTs by integrating ray tracing, protocol-stack emulation, and software-defined radio infrastructure, including Colosseum \cite{10643670}, the Open Wireless Digital Twin (OWDT) \cite{11196760}, NVIDIA AODT \cite{nvidia_aodt_docs}, and indoor over-the-air DT platforms \cite{10746401}. Open O-RAN testbeds further provide realistic environments for DT development and evaluation \cite{11039666,11152797}. More recent efforts enhance DT capabilities through site-specific ray tracing \cite{ropitault2025enabling}, AI-generated radio maps \cite{11575744}, and coordinated DTs for deployment optimization \cite{11202728}. Despite this progress, existing work primarily focuses on DT construction, propagation modeling, or platform validation.

\textbf{AI-Driven Digital Twin Applications for O-RAN.}
Wireless DTs have recently become an important platform for AI training and network optimization. Existing studies leverage DTs for link adaptation \cite{tsampazi2026ariadne}, synthetic data generation \cite{11152803}, closed-loop KPM inference and control \cite{hossen2026opentwin}, energy-efficient O-RAN optimization \cite{al2025maximising}, and robust AI deployment under dynamic O-RAN reconfigurations \cite{yu2026ranpilot}. These works demonstrate that DTs can effectively reduce the cost of data collection and enable safe AI development before deployment in operational networks. However, they generally assume that the underlying DT already provides sufficiently accurate network behavior. The impact of sim-to-real discrepancies on downstream AI performance is rarely investigated, and no existing work provides a systematic framework to measure and optimize DT fidelity before AI training.

\textbf{Digital Twin Calibration and Sim-to-Real Alignment.}
Improving DT fidelity \cite{masaracchia2023digital} has attracted increasing attention through both physics-based and learning-based approaches. NVIDIA AODT provides an official calibration workflow that adjusts material parameters using ray-tracing feedback \cite{nvidia_aodt_docs}, while AIRMap employs deep learning to generate accurate radio maps from sparse measurements \cite{11575744}. Learning-based wireless scene representations, such as NeRF2 \cite{10.1145/3570361.3592527}, further demonstrate the potential of neural models for radio propagation estimation. Nevertheless, existing calibration methods mainly focus on matching propagation characteristics or signal-level metrics, and do not explicitly optimize end-to-end network behavior. 

% \clearpage

% \vspace{-0.15in}
\section{Conclusion}
In this work, we presented a systematic study of the sim-to-real gap between a live 5G O-RAN deployment and its digital twin. We developed DTPO to calibrate uncertain environmental and radio parameters using real-network measurements. Our results show that, although exact channel reconstruction remains difficult, the calibrated digital twin can reproduce network-level behavior and support effective AI-RAN transfer. These findings highlight task-relevant network behavior as a more meaningful measure of digital-twin fidelity than instantaneous channel matching.
\vspace{-0.1in}

% \section*{Acknowledgments}

% \section*{Availability}

% \clearpage
\bibliographystyle{IEEEtran}
% \bibliography{\jobname}
\bibliography{references}

\end{document}